\documentclass[journal]{IEEEtran}
\usepackage[cmex10]{amsmath}
\usepackage{amssymb,amsfonts,bm,mathtools,amsthm}
\usepackage{graphicx}
\usepackage{float}\floatstyle{plaintop}\restylefloat{table}
\usepackage{booktabs,array}
\usepackage{algorithm}
\usepackage[noend]{algpseudocode}
\usepackage[T1]{fontenc}
\usepackage{cite}
\usepackage{tikz}\usetikzlibrary{positioning,shapes.geometric}
\usepackage[dvipsnames]{xcolor}
\usepackage[hidelinks]{hyperref}

\newtheorem{theorem}{Theorem}
\newtheorem{proposition}{Proposition}
\newtheorem{lemma}{Lemma}
\newtheorem{corollary}{Corollary}
\theoremstyle{remark}\newtheorem{remark}{Remark}

\newcommand{\bH}{\mathbf{H}}\newcommand{\bZ}{\mathbf{Z}}\newcommand{\bF}{\mathbf{F}}
\newcommand{\bI}{\mathbf{I}}\newcommand{\bR}{\mathbf{R}}\newcommand{\bx}{\mathbf{x}}
\newcommand{\by}{\mathbf{y}}\newcommand{\bn}{\mathbf{n}}\newcommand{\bs}{\mathbf{s}}
\newcommand{\bz}{\mathbf{z}}\newcommand{\bU}{\mathbf{U}}
\newcommand{\bC}{\mathbf{C}}\newcommand{\bL}{\mathbf{L}}\newcommand{\bE}{\mathbf{E}}
\newcommand{\bG}{\mathbf{G}}\newcommand{\bB}{\mathbf{B}}\newcommand{\bT}{\mathbf{T}}
\newcommand{\bPi}{\bm{\Pi}}\newcommand{\bDelta}{\bm{\Delta}}\newcommand{\bPsi}{\bm{\Psi}}
\newcommand{\hmn}{H}\newcommand{\Z}{\mathbb{Z}}
\begin{document}
\title{Geometry-Aware Equalization of Zak-OTFS}
\author{Mudasir~Ahmad~Sheikh and Robert~Calderbank%
\thanks{M. A. Sheikh and R. Calderbank are with the Department of Electrical and Computer Engineering, Duke University, Durham, NC, USA (e-mail: mudasir.sheikh@duke.edu; robert.calderbank@duke.edu). R. Calderbank is also with Cohere Technologies Inc., CA, USA.}}
\markboth{}{}
\maketitle

\begin{abstract}
We describe how to use the geometry of the effective channel support to reduce the complexity of Zak-OTFS equalization. We generate a family of orthonormal bases by applying generalized discrete affine Fourier transforms to the Zak-OTFS basis of carrier waveforms. The Zak-OTFS basis is parametrized by $M$ discrete delay shifts and by $N$ discrete Doppler shifts, and each basis in our family is associated with a line modulo $MN$ in the delay-Doppler plane. The channel taps on each line form a commutative group of delay and Doppler shifts, and the corresponding basis consists of its common eigenvectors. We show that an orthonormal basis associated with a line $L$ represents the effective channel as a banded matrix whose band width is the width of the projection of the support onto $L$. We assume delay and Doppler are coupled, so the support is an ellipse. The basis that minimizes equalization complexity is associated with the minor axis, found by lattice reduction in a logarithmic number of states. We prove a converse: no domain in the family achieves a width below the square root of the support area, so the reduction is optimal up to a constant. The receiver selects its domain from the channel estimate and solves the banded system exactly by a bordered banded Cholesky factorization, with no symbols reserved and no iterations. Only grid-preserving, that is integer, chirp rates keep the band, and the tolerance is a small fraction of $1/n$ rather than of a bin: an offset of one twentieth of $1/n$ raises the out-of-band energy at five diagonals from $3\times10^{-6}$ to $4\times10^{-2}$. In a coupled channel with sixteen-bin spreads, the receiver retains five diagonals where time needs eighteen and frequency sixteen, a nine- to eleven-fold reduction in complexity, and it matches direct delay-Doppler equalization down to a bit error rate of $10^{-5}$, where the coordinate domains floor.
\end{abstract}


\section{Introduction}
\begin{figure*}[t]\centering
\includegraphics[width=0.95\textwidth]{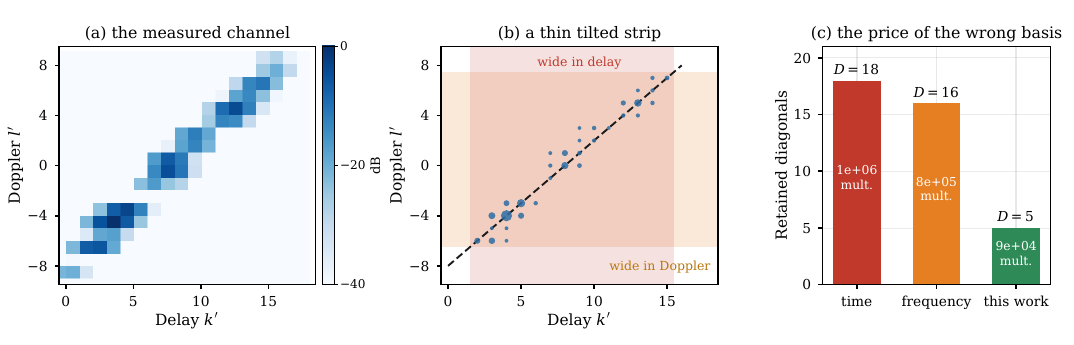}
\caption{(a) The tap energy of a coupled channel on the delay--Doppler grid, over a $40$~dB scale. Delay and Doppler are produced by the same geometry, so a path that arrives later is also shifted further in frequency. (b) The support is therefore a thin tilted strip rather than a rectangle, and both of its coordinate projections, shaded, are wide even though the strip is narrow. (c) The receiver pays for those projections: on the channel of Section~\ref{sec:results} the time domain needs eighteen diagonals and the frequency domain sixteen, while a domain chosen along the strip needs five, an order of magnitude in multiplications.}\label{fig:motivation}
\end{figure*}

\IEEEPARstart{T}{he} wireless links that sixth generation systems are expected to serve are no longer mildly time varying. High-speed rail, vehicle-to-everything traffic, unmanned aerial vehicles and low-Earth-orbit satellites all produce channels that are doubly dispersive, spread in delay by multipath and in Doppler by motion, and at the velocities involved the two spreads are comparable rather than one being negligible \cite{wang,shen2022random,zhang2025leo}. Orthogonal frequency division multiplexing was designed for the opposite regime, in which the channel is static over a symbol, and it degrades sharply once inter-carrier interference becomes comparable with the noise \cite{wang}.

Zak-OTFS addresses doubly dispersive channels by carrying information on quasi-periodic pulses in the delay--Doppler (DD) domain. When the delay period exceeds the delay spread of the effective channel and the Doppler period exceeds its Doppler spread (crystallization condition of \cite{bits22,bits23}), the input--output relation is predictable and non-fading: the response to one DD pilot determines the response at every carrier, so the receiver acquires the effective channel without a parametric path model, unlike multicarrier OTFS, where the effective channel is estimated through a sparse parametric model and sophisticated estimators are needed, such as sparse Bayesian learning with superimposed pilots \cite{sheikh2024bayesian} or correlated block-sparse priors \cite{sheikh2025RISOTFS} and without a cyclic prefix \cite{bits23,book}. Predictability has been confirmed over the air at sub-6~GHz and sub-THz frequencies \cite{zheng,parisi}, extended by spread and interleaved pilots \cite{ubadah,jayachandran2025interleaved}, and surveyed in \cite{mattuTut}. The cost of this predictability is interference: every one of the $MN$ carriers interferes with every other, so linear equalization in the DD domain inverts a matrix of order $MN$, at a cost cubic in the frame size.

Reducing that cost means finding a basis in which the structure of the channel matrix simplifies equalization. Two such bases are known for Zak-OTFS, and they are duals of each other. Mohammed \emph{et al.} \cite{mohammedFD} showed that the frequency-domain channel matrix is banded along Doppler and equalized it by banded inversion; Mattu \emph{et al.} \cite{mattuFD} reduced the cost to linear with conjugate gradients and studied estimated channels. In the time domain the matrix is banded along delay, and a receiver that measures both widths from its channel estimate and equalizes in whichever domain is cheaper pays the smaller of the two \cite{sheikhDuality}. For multicarrier OTFS, related structure has been exploited by partitioned LU factorization \cite{tiwari}, by block circulant structure \cite{surabhi}, by bandwidth-reducing reorderings in the massive MIMO setting \cite{sheikh2022low}, and, for non-ideal pulses, by the practical-pulse-shaped receiver of \cite{singh2022}; these assume on-grid delays and Dopplers and a cyclic prefix. A different route keeps the DD domain and precodes the frame so that each carrier can be equalized on its own \cite{precoded}, at the price of a precoding stage, and the arithmetic of the resulting receivers has been mapped onto parallel hardware in \cite{gpu}.

Our earlier work took this duality as far as two domains allow. There the receiver measured both band widths from its channel estimate and equalized in whichever domain was cheaper, paying the smaller of the delay and the Doppler width \cite{sheikhDuality}. The rule is efficient whenever one of the two spreads is small, which is the usual situation in terrestrial links, where rich scattering leaves the delay extent and the Doppler extent largely independent of each other. It offers nothing once the two spreads are comparable, since the smaller of two large widths is still large, and the saving vanishes in precisely the regime that makes Zak-OTFS worth using. The limit is not in how the receiver chooses, but in how little it has to choose from. Time and frequency are two domains among many, and the larger family they belong to, the chirp domains, is the subject of this paper.

When delay and Doppler are \emph{coupled}, it is no longer sufficient to choose between the time and frequency domains. In a non-terrestrial or airborne link the Doppler of a path is produced by the radial velocity along the same line of sight that produces its delay, so the paths lie near a line $\nu\approx s_{\rm c}\tau$ in the DD plane rather than filling a rectangle; the same geometry arises in high-speed rail with a dominant forward scatterer, and in satellite links where the common Doppler has been compensated but its slope across the delay spread has not \cite{shen2022random,zhang2025leo}. The support is then a thin tilted strip. Fig.~\ref{fig:motivation} shows the three steps of that argument: the measured channel, the strip it forms, and the price the coordinate domains pay for it. Its projection on the delay axis is wide, and so is its projection on the Doppler axis, even though the strip itself is thin: in the channels of Section~\ref{sec:results}, with sixteen-bin spreads in each coordinate, the time-domain receiver needs eighteen diagonals and the frequency-domain receiver sixteen, while the strip is five diagonals thick. Both receivers pay for a two-dimensional spread that the channel does not have.

The remedy is geometric, since the receiver should measure the channel along the strip rather than across it. This is what a chirp domain does. Multiplying the Zak-OTFS basis by a chirp and taking a Fourier transform yields another orthonormal basis in which the channel is banded again, but along a different direction of the delay--Doppler plane. The direction is set by the chirp rate, and the time and frequency domains are recovered at two particular rates. A receiver free to choose anywhere in this family bands the channel along the minor axis of the support, whatever the orientation of that support, and so reaches the channels on which a choice between two domains has nothing to offer. Chirps have a long history in doubly dispersive signaling. Orthogonal chirp division multiplexing replaces the Fourier basis by chirps of a fixed rate \cite{ocdm}, the discrete affine Fourier transform \cite{peiding,candan} generalizes the Fourier transform to a two-parameter family, and affine frequency division multiplexing (AFDM) tunes that family's chirp rate so that paths with distinct delays and Dopplers separate in the chirp domain \cite{afdm1,afdm2}, with banded detection built on the resulting structure \cite{afdmband} and comparative studies against OTFS in \cite{afdmsurvey}. Recent work observes, as we do, that chirp multiplication and the Fourier transform shear and rotate the DD plane, and that the chirp-domain channel is a projection of the two-dimensional spreading function \cite{zcchirp}.

What has not been done is to treat the chirp domain as a \emph{receiver-side} degree of freedom for a frame that is not itself made of chirps, to characterize the whole family of such domains algebraically, and to ask which member is optimal. That is the subject of this paper. The algebraic setting is the finite Heisenberg--Weyl group, whose normalizer is a metaplectic, representation of the symplectic group \cite{howe,calderbank97,appleby,hostens}; the same structure underlies the finite harmonic oscillator and its use in sequence design and radar \cite{gurevich}, and delay--Doppler channel estimation in almost linear complexity \cite{fish}. A unifying view of the modulation schemes proposed for doubly selective channels, including the chirp-based ones, has recently been given in \cite{mmc}, and the family we study here is the receiver-side counterpart of that picture. We show that the chirp domains generated by the Fourier transform and integer chirps realize the group of area-preserving integer coordinate changes of the DD plane, the symplectic group $\mathrm{SL}(2,\Z_n)$ of $2\times2$ integer matrices of determinant one taken modulo $n$, that in every member the channel remains a weighted sum of DD shifts, and that the band width is therefore the width of a one-dimensional projection of the channel support. Choosing a domain becomes choosing a direction, the optimum is found by lattice reduction, and a converse based on the area-preserving nature of the action bounds what any member can achieve.

\subsection{Relation to chirp-based waveforms}
This paper is not about the relative merits of Zak-OTFS and AFDM. The two are
mathematically equivalent: they belong to the single family of modulation schemes
identified in \cite{mmc}, and by Theorem~\ref{thm:symp} they are carried into one
another by the very transformations studied here, so the channel has the same
algebraic form in both. Whichever waveform is transmitted, the receiver is left
with a channel to equalize, and that is the subject of this paper. We present
results for Zak-OTFS, and the method applies equally well to AFDM.
What distinguishes the receiver proposed here from the chirp-domain detectors
above is therefore not the waveform but what is done with the chirp domain.
First, the chirp rate is a receiver-side variable, chosen per channel realization
once the effective channel is known, rather than a transmitter parameter fixed by
a rule derived for separable supports; we minimize the projection width over the
whole symplectic family by lattice reduction and prove a matching lower bound.
Second, the band is exact: the banded detectors of \cite{afdmband} obtain a
strictly banded system by inserting null symbols in the frame, which costs rate,
and the frequency-domain Zak-OTFS receiver of \cite{mattuFD} reserves a null space
for the same purpose; we keep the cyclic wrap-around and absorb it in a border, so
every position still carries data.


\subsection{Contributions}
\begin{itemize}
\item We show that the discrete affine Fourier transforms (DAFTs) built from the Fourier transform and integer chirps \emph{normalize} the finite Heisenberg--Weyl group, and therefore induce an (area-preserving) rotation of the discrete DD domain. The Zak-OTFS channel is consequently a weighted sum of DD shifts in every such domain, with taps transported by the symplectic map (Theorem~\ref{thm:symp}). Time and frequency are the two coordinate members.
\item We show that the band width in the domain indexed by a primitive direction $(\alpha,\beta)$ is the width of the projection $\alpha k'+\beta l'$ of the channel support, so that domain selection is a one-dimensional covering problem over the DD plane (Corollary~\ref{cor:width}), solvable exactly by Gauss lattice reduction in $\mathcal O(\log n)$ steps.
\item We prove a converse: for a support of area $A$ the width in any member of the family is at least $\sqrt{A}$, up to the constant implied by the shape of the support, so no chirp domain can beat the reduction by more than a constant factor (Theorem~\ref{thm:lb}). Over $40$ channels the measured minima exceed $\sqrt A$ by a median factor of $1.58$ and never by more than $2.2$.
\item We show that only grid-preserving chirps keep the structure: an integer rate leaves the DD lattice invariant, while a rate offset of one twentieth of $1/n$ raises the out-of-band energy at five diagonals by four orders of magnitude, so the tolerance is a fraction of $1/n$ and not of a bin (Lemma~\ref{lem:integer} and Fig.~\ref{fig:robust}).
\item We show that filter-induced noise coloring is transported by the same symplectic map, so the noise covariance is banded in the chirp domain as well, with a width that we measure to be comparable to the channel's; the exact LMMSE estimate is then obtained by a bordered banded Cholesky factorization at cost $\mathcal O(MN(\log N+D^2))$, with no reserved symbols and no iterations.
\item On a coupled channel with sixteen-bin delay and Doppler spreads, the receiver retains five diagonals where time needs eighteen and frequency sixteen, a factor of $10.9$ and $8.7$ in multiplications. It reproduces direct DD-LMMSE down to $10^{-5}$, whereas the coordinate receivers floor at $4.7\times10^{-4}$ and $1.5\times10^{-3}$ even at those widths, and fail outright at five diagonals.
\end{itemize}


\section{System Model}\label{sec:model}

\subsection{Transmitter}
Let $\tau_p$ and $\nu_p=1/\tau_p$ be the delay and Doppler periods, and sample the fundamental period with $M$ delay bins and $N$ Doppler bins, so that the frame carries $n=MN$ carriers, occupies bandwidth $B=M/\tau_p$ and duration $T=N/\nu_p$. Information symbols $x_{dd}[k,l]$, $k\in\{0,\dots,M-1\}$, $l\in\{0,\dots,N-1\}$, are placed on the DD lattice and extended quasi-periodically,
\begin{equation}\label{eq:qp}
x_{dd}[k+pM,l+qN]=e^{j2\pi\frac{pl}{N}}x_{dd}[k,l],\qquad p,q\in\Z .
\end{equation}
The inverse discrete Zak transform (IDZT) maps them to the time domain,
\begin{equation}\label{eq:idzt}
s[t]=\frac{1}{\sqrt N}\sum_{l=0}^{N-1}x_{dd}[t\bmod M,\,l]\,e^{j2\pi\frac{l\lfloor t/M\rfloor}{N}},
\end{equation}
and the samples are shaped by a filter $w_1$ and a window $W_2$,
\begin{equation}\label{eq:tx}
s(t)=\sqrt T\sum_{m\in\Z}s[m]\,W_2(m/B)\,w_1(t-m/B).
\end{equation}
The pair $(w_1,W_2)$ controls the tradeoff between time--bandwidth expansion and predictability \cite{jayachandran}: $w_1$ confines the signal to about $B$ hertz and $W_2$ to about $T$ seconds. We use the two filters of \cite{mohammedFD}: the Gaussian pulse $w_1(t)=(2\alpha)^{1/4}e^{-\alpha t^2}$ with a Gaussian window, and the sinc pulse $w_1(t)=\sqrt B\,\mathrm{sinc}(Bt)$ with a rectangular window.

\subsection{Channel}
The physical channel consists of $P$ propagation paths,
\begin{equation}\label{eq:phys}
h_{\rm phy}(\tau,\nu)=\sum_{i=1}^{P}h_i\,\delta(\tau-\tau_i)\,\delta(\nu-\nu_i),
\end{equation}
whose delays $\tau_i$ and Dopplers $\nu_i$ are \emph{not} constrained to the DD grid, so that the effective channel has fractional taps. The received signal is
\begin{equation}\label{eq:rx}
r(t)=\sum_{i=1}^{P}h_i\,s(t-\tau_i)\,e^{j2\pi\nu_i(t-\tau_i)}+n(t),
\end{equation}
with $n(t)$ white Gaussian of power spectral density $N_0$.

The channels of interest here are \emph{delay--Doppler coupled}. In a non-terrestrial or airborne link the Doppler of a path is produced by the radial velocity along the same line of sight that produces its delay, so that
\begin{equation}\label{eq:coupled}
\nu_i\approx s_{\rm c}\,\tau_i+\eta_i,\qquad |\eta_i|\ll\nu_{\max},
\end{equation}
where the coupling slope $s_{\rm c}$ is set by the geometry and $\eta_i$ collects local scattering. The support of the effective channel in the DD plane is then a thin strip about a line, rather than a rectangle, which is the structure this paper exploits.

\subsection{Receiver}
The receiver matched-filters with $w_1$, applies the window, samples at $t/B$ and periodizes with period $n$ \cite{mohammedFD},
\begin{align}
y(t)&=\frac{1}{\sqrt T}W_2^*(t)\int w_1^*(u-t)\,r(u)\,du,\label{eq:mf}\\
y_T[t]&=\sum_{p\in\Z}y\Big(\frac{t+pn}{B}\Big),\qquad t\in\{0,\dots,n-1\},\label{eq:per}
\end{align}
and the discrete Zak transform (DZT) of $y_T$ gives the received DD samples
\begin{equation}\label{eq:dzt}
y_{dd}[k,l]=\frac{1}{\sqrt N}\sum_{q=0}^{N-1}y_T[k+qM]\,e^{-j2\pi\frac{ql}{N}} .
\end{equation}

\subsection{Delay--Doppler input--output relation}
Combining \eqref{eq:idzt}--\eqref{eq:dzt} yields the DD-domain relation
\begin{equation}\label{eq:io}
\begin{split}
y_{dd}[k,l]=\sum_{k',l'\in\Z} & h[k',l']\,x_{dd}[k-k',l-l']\\
&\times e^{j2\pi\frac{l'(k-k')}{n}}+n_{dd}[k,l],
\end{split}
\end{equation}
where $h[k',l']$ is the $n$-periodic \emph{effective} channel, that is the physical channel convolved with the cross-ambiguity function of the transmit and receive filters. Writing $\by$, $\bx$ and $\bn$ for the frame stacked delay-major gives the vector model
\begin{equation}\label{eq:yHx}
\by=\bH\bx+\bn,\quad \mathbb E[\bx\bx^\hmn]=\bI,\quad \mathbb E[\bn\bn^\hmn]=N_0\bR,
\end{equation}
in which $\bR$ captures the noise coloring introduced by the receive filter and window; $\bR=\bI$ for the sinc pulse with a rectangular window, and $\bR\neq\bI$ for the Gaussian pulse.

Two properties of \eqref{eq:io} matter here. First, because $\tau_p$ exceeds the delay spread and $\nu_p$ exceeds the Doppler spread, the relation is predictable: the response to a single DD pilot determines $h[k',l']$ at every carrier \cite{bits22,bits23}, so the receiver acquires the effective channel without a parametric path model. Second, the support of $h$ in the DD plane inherits the geometry of \eqref{eq:coupled}, thickened by the ambiguity function of the filters.

\subsection{The operator form of the channel}
The structure the paper builds on is algebraic. Let $\bPi$ be the cyclic shift and $\bDelta=\mathrm{diag}(\omega^0,\dots,\omega^{n-1})$ with $\omega=e^{j2\pi/n}$, so that $\{\bPi^{k'}\bDelta^{l'}\}$ generates the finite Heisenberg--Weyl group, with
\begin{equation}\label{eq:hw}
\bDelta^{l'}\bPi^{k'}=\omega^{k'l'}\,\bPi^{k'}\bDelta^{l'} .
\end{equation}

\begin{proposition}[Operator form \cite{sheikhDuality}]\label{prop:op}
With $\bZ$ the unitary DZT matrix,
\begin{equation}\label{eq:HT}
\bH=\bZ\,\bH_T\,\bZ^\hmn,\quad
\bH_T=\sum_{k',l'} h[k',l']\,\bPi^{k'}\bDelta^{l'},
\end{equation}
and likewise $\bR=\bZ\bR_T\bZ^\hmn$ with $\bR_T=\sum r[k',l']\bPi^{k'}\bDelta^{l'}$. The identity holds for any pulse shaping filter and for fractional delays and Dopplers.
\end{proposition}

Since $\bPi^{k'}\bDelta^{l'}$ has its nonzero entries on cyclic diagonal $k'$, Proposition~\ref{prop:op} says that $\bH_T$ is cyclically banded with a width equal to the \emph{delay} extent of $h$, and that $\bF\bH_T\bF^\hmn$ is banded with a width equal to its \emph{Doppler} extent \cite{sheikhDuality}. These are the two known domains.

\subsection{Cost of direct equalization, and invariance}
The LMMSE estimate follows from the orthogonality principle,
\begin{equation}\label{eq:lmmsedd}
\hat\bx=\bH^\hmn\big(\bH\bH^\hmn+N_0\bR\big)^{-1}\by ,
\end{equation}
and computing it in the DD domain costs $\mathcal O(n^3)$: about $1.0\times10^9$ complex multiplications for the frame of Section~\ref{sec:results}, which is far beyond a real-time budget. The cost is not caused by the amount of interference, which the channel fixes, but by how that interference is \emph{arranged} in the matrix. Since a unitary change of basis leaves the estimate unchanged,
\begin{equation}\label{eq:lmmse}
\hat\bx=\bZ\,\bU^\hmn\bH_\bU^\hmn\big(\bH_\bU\bH_\bU^\hmn+N_0\bR_\bU\big)^{-1}\bU\,\bZ^\hmn\by,
\end{equation}
with $\bH_\bU=\bU\bH_T\bU^\hmn$ and $\bR_\bU=\bU\bR_T\bU^\hmn$, the receiver is free to choose the basis in which it solves. Time and frequency are the choices $\bU=\bI$ and $\bU=\bF$. The question of this paper is which other $\bU$ preserve \eqref{eq:HT} and make the band narrow.

\section{Chirp Domains and the Symplectic Action}\label{sec:chirp}
\subsection{The family}
For $n$ odd let $2^{-1}$ denote the inverse of $2$ modulo $n$ and define the \emph{integer chirp}
\begin{equation}\label{eq:chirp}
\bC_c=\mathrm{diag}\big(\omega^{\,c\,2^{-1}t^2}\big)_{t=0}^{n-1},\qquad c\in\Z_n .
\end{equation}
The chirp domains are the images of the unitaries generated by $\bC_c$ and $\bF$. Two generators suffice for everything we need:
\begin{equation}\label{eq:Utwo}
\bU_{c_1,c_2}=\bF\,\bC_{c_2}\,\bF\,\bC_{c_1}.
\end{equation}

\begin{theorem}[Symplectic conjugation]\label{thm:symp}
Let $n$ be odd. Then
\begin{align}\label{eq:conj}
\bC_c\,\bPi^{k'}\bDelta^{l'}\,\bC_c^\hmn&=\gamma_1\,\bPi^{k'}\bDelta^{\,l'+ck'},\nonumber\\
\bF\,\bPi^{k'}\bDelta^{l'}\,\bF^\hmn&=\gamma_2\,\bPi^{\,l'}\bDelta^{-k'},
\end{align}
with unimodular $\gamma_1,\gamma_2$. Consequently, for every $\bU$ in the family there is a symplectic matrix $S\in \mathrm{SL}(2,\Z_n)$, that is a $2\times2$ integer matrix with $\det S=1\bmod n$, such that
\begin{equation}\label{eq:HU}
\bU\,\bH_T\,\bU^\hmn=\sum_{k',l'} \tilde h[k',l']\;\bPi^{k'}\bDelta^{l'},
\end{equation}
with $\tilde h\big(S(k',l')\big)=\gamma(k',l')\,h(k',l')$,
where $|\gamma|=1$. For $\bU_{c_1,c_2}$ of \eqref{eq:Utwo} the first coordinate of $S(k',l')$ is
\begin{equation}\label{eq:dir}
\alpha k'+\beta l',\qquad (\alpha,\beta)=(c_1c_2-1,\;c_2).
\end{equation}
\end{theorem}

\begin{proof}
For the chirp, $(\bC_c\bPi^{k'}\bDelta^{l'}\bC_c^\hmn)[t,t-k']=\omega^{c2^{-1}(t^2-(t-k')^2)+l'(t-k')}=\omega^{c2^{-1}k'^2}\,\omega^{(ck'+l')(t-k')}$, which is the entry of $\bPi^{k'}\bDelta^{l'+ck'}$ up to the constant $\omega^{c2^{-1}k'^2}$. For the Fourier transform, $\bF\bPi\bF^\hmn=\bDelta^{-1}$ and $\bF\bDelta\bF^\hmn=\bPi$, and the claim follows by taking powers and collecting the commutation phases $\omega^{k'l'}$ of Lemma~1 of \cite{sheikhDuality}. The maps $(k',l')\mapsto(k',l'+ck')$ and $(k',l')\mapsto(l',-k')$ are the shear and the rotation, which generate $\mathrm{SL}(2,\Z_n)$; composing the four factors of \eqref{eq:Utwo} gives \eqref{eq:dir}. Since conjugation is linear and $\{\bPi^{k'}\bDelta^{l'}\}$ is a basis of $\mathbb C^{n\times n}$, \eqref{eq:HU} follows by transporting coefficients.
\end{proof}

Theorem~\ref{thm:symp} says that the channel never stops being a weighted sum of shifts: a chirp domain reshuffles the DD plane by an area-preserving integer map and leaves the algebraic form \eqref{eq:HT} intact. The two coordinate members are $\bU=\bI$, with $(\alpha,\beta)=(1,0)$, and $\bU=\bF$, with $(\alpha,\beta)=(0,1)$.

\subsection{Band width is a projection width}
\begin{corollary}[Width]\label{cor:width}
Let $\mathcal S=\{(k',l'):h[k',l']\neq0\}$ and let $\bU$ realize the primitive direction $(\alpha,\beta)$ in the sense of \eqref{eq:dir}. Then $\bU\bH_T\bU^\hmn$ is cyclically banded with
\begin{equation}\label{eq:Dwidth}
D(\alpha,\beta)=\big|\{\alpha k'+\beta l'\bmod n:\ (k',l')\in\mathcal S\}\big|_{\mathrm{cyc}},
\end{equation}
the width of the smallest cyclic interval containing the projection of $\mathcal S$ along $(\alpha,\beta)$. In particular $D(1,0)$ is the delay extent and $D(0,1)$ the Doppler extent of the channel.
\end{corollary}

\begin{proof}
By \eqref{eq:HU} the transported taps sit at $S(k',l')$, and a tap at $(a,b)$ contributes only to cyclic diagonal $a$. The first coordinate of $S(k',l')$ is $\alpha k'+\beta l'$ by \eqref{eq:dir}.
\end{proof}

\begin{figure*}[t]\centering
\includegraphics[width=0.95\textwidth]{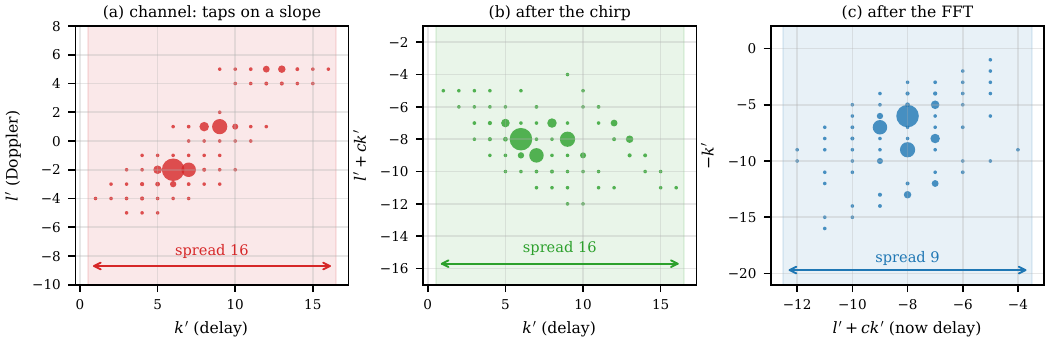}
\caption{The mechanism, on a measured coupled channel, with marker area proportional to tap power. (a) The channel places the taps on a slope: a path that is late is also Doppler shifted, because the same geometry produces both. The horizontal spread, which is the delay extent, is $16$ bins, and it is this extent that sets the band of $\bH_T$. (b) Multiplying by a chirp of rate $c$ adds $ck'$ to the Doppler index of every tap and leaves the delay index alone, which is the shear of \eqref{eq:conj}. Choosing $c$ to cancel the slope of the channel bunches the taps vertically, but the horizontal spread is still $16$: the bunching is in the wrong coordinate, and on its own it buys nothing. (c) The Fourier transform exchanges the two coordinates, so the bunched quantity $l'+ck'$ becomes the one that indexes diagonals, and the spread falls to $9$. The chirp bunches; the Fourier transform makes the bunching count.}\label{fig:symp}
\end{figure*}

For a support contained in a strip of slope $s$, choosing $(\alpha,\beta)$ orthogonal to the strip collapses the projection to the strip's thickness, which is the mechanism of this paper.

Fig.~\ref{fig:symp} separates that mechanism into its two physical steps on a measured channel, and the separation is worth making because the two steps do different work. The chirp acts first. Its instantaneous frequency grows linearly with time, so a path that arrives later is read at a higher frequency: a delay is converted into an apparent Doppler at a rate $c$ set by the chirp, which is the shear $(k',l')\mapsto(k',l'+ck')$ of \eqref{eq:conj}. A coupled channel has already imposed the opposite conversion through its geometry, so choosing $c$ to cancel the channel's slope leaves every tap at essentially the same Doppler. Panel~(b) shows that cancellation, and it also shows why it is not yet enough: the taps are bunched vertically, but the delay index, which is what counts diagonals, is untouched and still spans $16$ bins. The Fourier transform then exchanges the two coordinates, $(k',l')\mapsto(l',-k')$, so that the bunched quantity $l'+ck'$ becomes the index of the diagonals, and the spread falls to $9$ in panel~(c).

Three further observations follow from Theorem~\ref{thm:symp}. The number of taps is the same in all three panels, since both operations are area preserving, so no approximation has been made and the three pictures are the same channel in three bases. The extent along the second coordinate grows in panel~(c), which is the price of the rotation and is invisible to the receiver, because only the first coordinate indexes diagonals. And the rate $c$ must be an integer: it is the number of Doppler bins by which a tap moves per bin of delay, so a fractional $c$ sends taps off the lattice, where their energy spreads over many bins and the bunching of panel~(b) is lost. Lemma~\ref{lem:integer} states this, and Section~\ref{sec:results} measures how little room there is. The extents quoted in Fig.~\ref{fig:symp} are full extents, down to taps carrying $10^{-6}$ of the peak power; at the tolerance $\varepsilon_0=10^{-3}$ used throughout the paper the same channel needs $12$ diagonals in time and $5$ in the selected chirp domain.

\subsection{How narrow can a domain be?}
Corollary~\ref{cor:width} turns domain selection into the search for the direction of smallest projection, which is a lattice problem. Let $\Lambda$ be the lattice generated by the DD grid and let $\mathcal S$ have area $A$, measured as the number of taps carrying the channel power.

\begin{theorem}[Converse]\label{thm:lb}
For any primitive $(\alpha,\beta)$,
\begin{equation}\label{eq:lb}
D(\alpha,\beta)\;\ge\;\frac{A}{D(\alpha^\perp)},\qquad\text{hence}\qquad
\min_{(\alpha,\beta)}D(\alpha,\beta)\;\ge\;\sqrt{A}
\end{equation}
whenever the complementary width $D(\alpha^\perp)$ does not exceed $\min_{(\alpha,\beta)}D(\alpha,\beta)$; that is, no chirp domain achieves a band narrower than the square root of the support area.
\end{theorem}

\begin{proof}
A member of the family acts on the DD plane by $S\in\mathrm{SL}(2,\Z_n)$, so it preserves area: the image $S\mathcal S$ has the same number of taps. What follows is the two-dimensional case of the bounding-box inequality of the geometry of numbers \cite{cassels}. The image is contained in the product of its two coordinate projections, whose widths are $D(\alpha,\beta)$ and $D(\alpha^\perp)$, so $A\le D(\alpha,\beta)\,D(\alpha^\perp)$. Taking the direction that minimizes the first width and bounding the second by the same quantity gives \eqref{eq:lb}.
\end{proof}

The bound holds in all our measurements, with a median ratio of $1.58$ (Fig.~\ref{fig:area}), so the reduction is not merely a heuristic: it is optimal over the family up to a small constant. The minimizing direction is found by Gauss reduction on the $2\times2$ Gram matrix of the second moments of $\mathcal S$, which terminates in $\mathcal O(\log n)$ steps; in all our channels the search over primitive directions with $|\alpha|,|\beta|\le6$ returned the same minimizer.

\subsection{Only integer chirp rates preserve the band}
\begin{lemma}[Grid preservation]\label{lem:integer}
The conjugation \eqref{eq:conj} maps shifts to shifts if and only if $c\in\Z_n$. For $c\notin\Z_n$ the image of $\bPi^{k'}\bDelta^{l'}$ is a sum of shifts whose Doppler coordinates are spread by the fractional part of $ck'$, and the matrix is no longer banded.
\end{lemma}
\begin{proof}
The entry computation in the proof of Theorem~\ref{thm:symp} produces the factor $\omega^{(ck'+l')(t-k')}$, which is a single Doppler shift exactly when $ck'$ is an integer modulo $n$ for every $k'$ in the support, that is when $c\in\Z_n$. Otherwise the factor is a chirp in $t$, whose expansion in the shift basis has coefficients spread along the Doppler axis.
\end{proof}

Lemma~\ref{lem:integer} is a strong constraint in practice: the optimal real slope must be rounded to an integer direction, and the residual tilt thickens the strip by at most the rounding error times the delay extent. Fig.~\ref{fig:robust} shows that the penalty for leaving the lattice is not gradual, and that it is governed by $1/n$ rather than by the bin: an offset of one twentieth of $1/n$ already raises the out-of-band energy at five diagonals from $3\times10^{-6}$ to $4\times10^{-2}$.

\section{The Proposed Receiver}\label{sec:rx}
Theorem~\ref{thm:symp} and Corollary~\ref{cor:width} reduce receiver design to three questions: which direction to project along, how to realize the corresponding unitary, and how to solve the resulting banded system without approximation. This section answers them in order, states the algorithm, and counts its cost.

\subsection{Selecting the direction}
Write $\mu[u]=\sum_{\alpha k'+\beta l'\equiv u}|h[k',l']|^2$ for the projection profile of the channel power along a primitive direction $(\alpha,\beta)$, and define the out-of-band energy of a window of $D$ consecutive positions,
\begin{equation}\label{eq:eps}
\varepsilon_{\alpha,\beta}(D)=1-\max_{u_0}\frac{\sum_{u=u_0}^{u_0+D-1}\mu[u]}{\sum_u\mu[u]} .
\end{equation}
The receiver solves
\begin{equation}\label{eq:rule}
(\alpha^\star,\beta^\star)=\arg\min_{(\alpha,\beta)}D_{\alpha,\beta},\;\;
D_{\alpha,\beta}=\min\{D:\varepsilon_{\alpha,\beta}(D)\le\varepsilon_0\}.
\end{equation}
Two facts make \eqref{eq:rule} practical. First, $\mu$ is obtained from the estimate by one pass over the taps and prefix sums, so evaluating a direction costs $\mathcal O(|\mathcal S|+n)$ and no matrix is formed. Second, the search is finite and small.

\begin{lemma}[Bounded search]\label{lem:search}
Let $\mathcal S$ be contained in a strip of thickness $\delta$ about a line of rational slope $p/q$ in lowest terms. If $\max(|p|,|q|)\le K$ then the minimizer of \eqref{eq:rule} may be taken with $|\alpha|,|\beta|\le K$, and the search visits $\mathcal O(K^2)$ directions.
\end{lemma}
\begin{proof}
The projection of a strip of thickness $\delta$ and length $L$ along $(\alpha,\beta)$ has width at least $|\alpha p+\beta q|L/\|(\alpha,\beta)\|$, which exceeds $\delta$ unless $(\alpha,\beta)$ is parallel to $(-q,p)$ up to the rounding allowed by $\delta$. Hence directions with $|\alpha|,|\beta|>K$ cannot be minimizers, and primitivity restricts the count to $\mathcal O(K^2)$ by the density of coprime pairs.
\end{proof}

In the channels of Section~\ref{sec:results} the minimizer always satisfied $|\alpha|,|\beta|\le2$, and an exhaustive search over $|\alpha|,|\beta|\le6$ returned it in every case. Asymptotically the search is unnecessary: the minimizer is the shortest vector of the lattice dual to the second-moment form of $\mathcal S$, which Gauss reduction returns in $\mathcal O(\log\max(|\alpha|,|\beta|))$ steps \cite{nguyen}, so selection is logarithmic rather than quadratic in the slope.

\subsection{Realizing the domain}
\begin{lemma}[Realization]\label{lem:realize}
Let $(\alpha,\beta)$ be primitive with $\gcd(\beta,n)=1$. Then $\bU_{c_1,c_2}$ of \eqref{eq:Utwo} realizes the direction $(\alpha,\beta)$ for
\begin{equation}\label{eq:c1c2}
c_2=\beta\bmod n,\quad c_1=(\alpha+1)\,\beta^{-1}\bmod n ,
\end{equation}
and $\bU_{c_1,c_2}$ costs two length-$n$ FFTs and two pointwise products, that is $n\log_2 n+2n$ complex multiplications. If $\gcd(\beta,n)>1$, the equivalent direction $(-\beta,\alpha)$, reached by one further Fourier transform, satisfies the condition whenever $\gcd(\alpha,n)=1$; since $\gcd(\alpha,\beta)=1$, at least one of the two applies.
\end{lemma}
\begin{proof}
Substituting \eqref{eq:c1c2} in \eqref{eq:dir} gives $c_1c_2-1=\alpha$ and $c_2=\beta$. The cost is that of \eqref{eq:Utwo}. For the last claim, a common factor of $n$ cannot divide both $\alpha$ and $\beta$.
\end{proof}

Lemma~\ref{lem:realize} is where the arithmetic of the frame enters: $n=MN$ is composite, so $\Z_n$ is not a field and some directions are unreachable by a two-chirp word. The remedy costs one FFT, and the obstruction never blocks both members of a conjugate pair.

\subsection{Exactness of the change of domain}
\begin{proposition}[Invariance]\label{prop:inv}
For any unitary $\bU$, the LMMSE estimator \eqref{eq:lmmse} computed in the domain $\bU$ equals the one computed in the DD domain. In particular, the only approximation in the proposed receiver is the truncation of the band, and that truncation is quantified by \eqref{eq:eps}.
\end{proposition}
\begin{proof}
With $\bH_\bU=\bU\bH_T\bU^\hmn$ and $\by_\bU=\bU\bZ^\hmn\by$, the matrix $\bH_\bU\bH_\bU^\hmn+N_0\bR_\bU=\bU(\bH_T\bH_T^\hmn+N_0\bR_T)\bU^\hmn$, so its inverse is conjugated by the same $\bU$ and the $\bU^\hmn$ on the left of \eqref{eq:lmmse} cancels it. Unitarity also preserves the Gaussian noise statistics, so the orthogonality principle holds in either domain.
\end{proof}

\begin{proposition}[Noise transport]\label{prop:noise}
If $\bR_T=\sum_{k',l'} r[k',l']\bPi^{k'}\bDelta^{l'}$ then $\bR_\bU=\sum \tilde r[k',l']\bPi^{k'}\bDelta^{l'}$ with $\tilde r(S(k',l'))=\gamma(k',l')r(k',l')$, so the covariance is banded in the chirp domain with width equal to the projection width of the noise tap support. Consequently $\bPsi_\bU=\bH_\bU\bH_\bU^\hmn+N_0\bR_\bU$ is Hermitian positive definite and cyclically banded with half-bandwidth
\begin{equation}
w=\max\{D_{\alpha,\beta}(h)-1,\ D_{\alpha,\beta}(r)-1\}.
\end{equation}
\end{proposition}
\begin{proof}
Theorem~\ref{thm:symp} applies verbatim to any matrix written in the shift basis, and $\bR_T$ is such a matrix because the receive filter and window are themselves generated by delay and Doppler operations \cite{sheikhDuality}. Positive definiteness is preserved by conjugation, and the band of a sum is the larger of the two bands.
\end{proof}

Proposition~\ref{prop:noise} is the step that makes the gain real rather than nominal. A narrow channel band is useless if the regularizer is dense; here the noise taps form a blob about the origin whose projection is narrow in every direction, and we measure five diagonals against four for the channel in the selected domain.

\subsection{Exact solution of the cyclically banded system}
The matrix $\bPsi_\bU$ is banded except for the $w\times w$ corners created by quasi-periodicity. Partitioning with $Q=n-w$,
\begin{equation}\label{eq:part}
\bPsi_\bU=\begin{bmatrix}\bT&\bB\\ \bB^\hmn&\bC\end{bmatrix}
=\bL_{\bPsi}\bL_{\bPsi}^\hmn,\quad
\bL_{\bPsi}=\begin{bmatrix}\bL&\mathbf 0\\ \bE^\hmn&\bG\end{bmatrix},
\end{equation}
where $\bT\in\mathbb C^{Q\times Q}$ is strictly banded with half-bandwidth $w$, and $\bB$, $\bC$ collect the border. Equating blocks gives
\begin{equation}\label{eq:blocks}
\bL\bL^\hmn=\bT,\quad \bL\bE=\bB,\quad \bG\bG^\hmn=\bC-\bE^\hmn\bE .
\end{equation}

\begin{theorem}[Exact banded solve]\label{thm:solve}
The system $\bPsi_\bU\bz=\by_\bU$ is solved exactly by one banded Cholesky factorization \cite{golub} of $\bT$, $w$ banded forward substitutions for $\bE$, one dense Cholesky factorization of order $w$, and four triangular substitutions, at a total cost of
\begin{equation}\label{eq:cost}
\mathcal O\!\big(MN(\log N+D^2)\big)
\end{equation}
complex multiplications, with no symbol reserved, no extended symbol vector, and no iteration. The count is fixed before the frame arrives.
\end{theorem}
\begin{proof}
Every wrap-around entry of $\bPsi_\bU$ has row and column indices differing by at least $Q$, hence lies in $\bB$, $\bB^\hmn$ or $\bC$, so $\bT$ is strictly banded and admits a banded Cholesky factorization at $\mathcal O(Qw^2)$ \cite{sheikh2022low}. The second equation of \eqref{eq:blocks} is $w$ banded triangular solves at $\mathcal O(Qw)$ each, the third is a dense factorization at $\mathcal O(w^3)$, and the four substitutions cost $\mathcal O(Qw+w^2)$. Assembling the $D(D+1)/2$ diagonals of $\bPsi_\bU$ from those of $\bH_\bU$ costs $\mathcal O(nD^2)$, computing the diagonals of $\bH_\bU$ from the taps costs $D$ FFTs, and the two domain rotations cost $\mathcal O(n\log n)$ by Lemma~\ref{lem:realize}. With $w=D-1$ and $Q=n-w$ the total is \eqref{eq:cost}. Exactness is Proposition~\ref{prop:inv} together with the fact that \eqref{eq:blocks} is an identity, not an approximation.
\end{proof}

\begin{remark}[Comparison]
Three devices have been used to obtain a strictly banded system from a cyclically banded one: extending the symbol vector so that edge entries duplicate symbols from the opposite edge \cite{mohammedFD}, forcing the first and last samples to zero and mounting data on the null space of the transform \cite{mattuFD}, and inserting null symbols in the frame \cite{afdmband}. The first two are specific to Zak-OTFS and the third to AFDM, and all three either duplicate or sacrifice degrees of freedom. The border in \eqref{eq:part} does neither: it carries the wrap-around exactly, at the $\mathcal O(nw^2)$ cost of the same order as the banded factorization itself.
\end{remark}

\subsection{Truncation}
Retaining $D$ diagonals replaces $\bH_\bU$ by $\bH_D$ and discards $\bE_D=\bH_\bU-\bH_D$.
\begin{lemma}[Truncation]\label{lem:trunc}
Let $\bar\varepsilon=\varepsilon_{\alpha^\star,\beta^\star}(D)\,\|\bH_\bU\|_F^2/n$ be the discarded power per symbol. Charging it to the noise, that is replacing $N_0\bR_\bU$ by $N_0\bR_\bU+\bar\varepsilon\bI$, leaves the system banded and bounds the post-equalization signal-to-interference-plus-noise ratio by $1/\bar\varepsilon$ from above.
\end{lemma}
\begin{proof}
The substitution changes only the diagonal, so the band is unchanged; the bound follows by treating $\bE_D\bs$ as independent interference of average power $\bar\varepsilon$ and applying the LMMSE error expression, as in \cite{sheikhDuality}.
\end{proof}
Lemma~\ref{lem:trunc} is why \eqref{eq:rule} is stated with a tolerance rather than a fixed width: the receiver chooses $D$ so that $\bar\varepsilon$ falls below the noise floor it operates at. Section~\ref{sec:results} shows that in the selected domain five diagonals achieve $\varepsilon\le10^{-3}$, whereas the coordinate domains need thirteen to fifteen for the same tolerance and still floor at a measurable error rate.

\subsection{The algorithm}

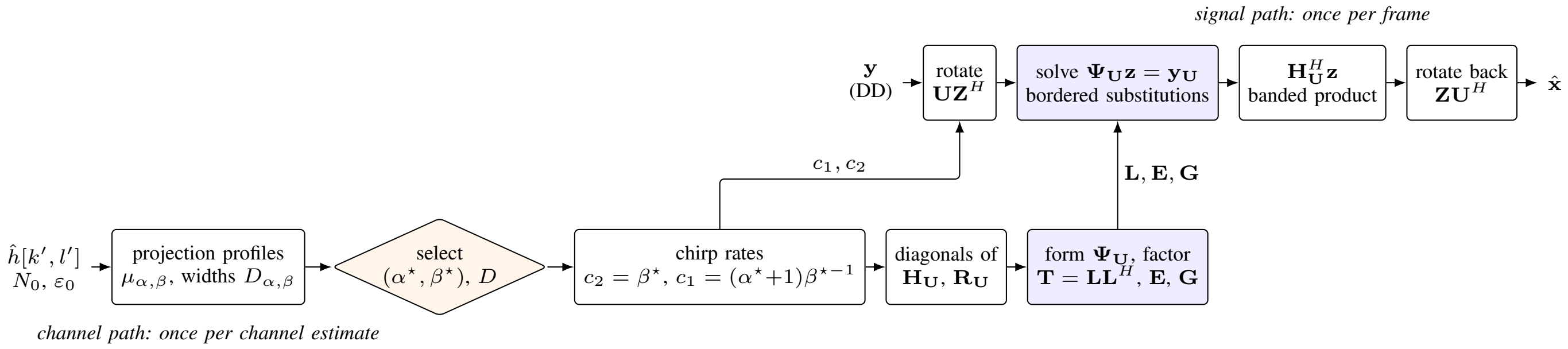
\begin{figure*}[t]\centering
\resizebox{\textwidth}{!}{%
\begin{tikzpicture}[font=\scriptsize, >=latex, rounded corners=1.5pt,
  blk/.style={draw, rounded corners=1.5pt, align=center, minimum height=9mm, inner xsep=3pt, inner ysep=2.5pt},
  key/.style={blk, fill=blue!7},
  dec/.style={draw, diamond, aspect=2.2, align=center, inner xsep=1pt, inner ysep=0pt, fill=orange!8},
  lbl/.style={align=center}]
\node[lbl] (y) {$\by$\\(DD)};
\node[blk, right=2.4mm of y] (rot) {rotate\\$\bU\bZ^\hmn$};
\node[key, right=2.4mm of rot] (solve) {solve $\bPsi_\bU\bz=\by_\bU$\\bordered substitutions};
\node[blk, right=2.4mm of solve] (prod) {$\bH_\bU^\hmn\bz$\\banded product};
\node[blk, right=2.4mm of prod] (back) {rotate back\\$\bZ\bU^\hmn$};
\node[lbl, right=2.4mm of back] (xh) {$\hat\bx$};
\draw[->] (y)--(rot); \draw[->] (rot)--(solve); \draw[->] (solve)--(prod);
\draw[->] (prod)--(back); \draw[->] (back)--(xh);
\node[key, below=13mm of solve] (fac) {form $\bPsi_\bU$, factor\\$\bT=\bL\bL^\hmn$, $\bE$, $\bG$};
\node[blk, left=2.4mm of fac] (diag) {diagonals of\\$\bH_\bU$, $\bR_\bU$};
\node[blk, left=2.4mm of diag] (rate) {chirp rates\\$c_2=\beta^\star$, $c_1=(\alpha^\star{+}1)\beta^{\star-1}$};
\node[dec, left=3.2mm of rate] (sel) {select\\$(\alpha^\star,\beta^\star)$, $D$};
\node[blk, left=3.2mm of sel] (marg) {projection profiles\\$\mu_{\alpha,\beta}$, widths $D_{\alpha,\beta}$};
\node[lbl, left=2.4mm of marg] (h) {$\hat h[k',l']$\\$N_0$, $\varepsilon_0$};
\draw[->] (h)--(marg); \draw[->] (marg)--(sel); \draw[->] (sel)--(rate);
\draw[->] (rate)--(diag); \draw[->] (diag)--(fac);
\draw[->] (fac.north)--node[right, font=\scriptsize, inner sep=2pt]{$\bL,\bE,\bG$}(solve.south);
\draw[->] (rate.north) -- ++(0,6mm) -| node[pos=0.25, above, font=\scriptsize, inner sep=2pt]{$c_1,c_2$} (rot.south);
\node[font=\scriptsize\itshape, above=1.2mm of prod.north] {signal path: once per frame};
\node[font=\scriptsize\itshape, below=1.2mm of marg.south] {channel path: once per channel estimate};
\end{tikzpicture}}
\caption{Flow of the proposed receiver. The channel path turns the estimated taps into a projection direction, a pair of chirp rates and a factorization; the signal path rotates each frame into the selected chirp domain, solves the banded system by substitutions, and rotates back. The diamond is the selection rule \eqref{eq:rule}, which also fixes the band width $D$.}\label{fig:flow}
\end{figure*}

\begin{algorithm}[t]\small
\caption{Chirp-domain LMMSE receiver for Zak-OTFS}\label{alg:rx}
\begin{algorithmic}[1]
\Require DD samples $\by$; estimated taps $\hat h[k',l']$; noise level $N_0$; tolerance $\varepsilon_0$
\Statex \emph{Channel path, once per channel estimate}
\State Form the projection profiles $\mu$ and widths $D_{\alpha,\beta}$ by \eqref{eq:eps}; select $(\alpha^\star,\beta^\star)$ and $D$ by \eqref{eq:rule}
\State Obtain $(c_1,c_2)$ from \eqref{eq:c1c2}; if $\gcd(\beta^\star,n)>1$, rotate once and use $(-\beta^\star,\alpha^\star)$
\State Compute the retained diagonals of $\bH_\bU$ and of $\bR_\bU$ from the transported taps (Theorem~\ref{thm:symp}, Proposition~\ref{prop:noise})
\State Assemble the diagonals of $\bPsi_\bU$ and factor it by \eqref{eq:blocks}: banded Cholesky $\bL$, border $\bE$, Schur factor $\bG$
\Statex \emph{Signal path, once per frame}
\State $\by_\bU\leftarrow\bU_{c_1,c_2}\bZ^\hmn\by$ \Comment{two FFTs and two chirp products}
\State Solve $\bPsi_\bU\bz=\by_\bU$ by four triangular substitutions (Theorem~\ref{thm:solve})
\State $\hat\bx\leftarrow\bZ\,\bU_{c_1,c_2}^\hmn\,\bH_\bU^\hmn\bz$; slice to the constellation
\end{algorithmic}
\end{algorithm}
Fig.~\ref{fig:flow} shows the same receiver as a flow diagram, and Algorithm~\ref{alg:rx} states it in detail. The channel path is repeated only when the estimate or the noise level changes; a receiver that equalizes several frames per estimate pays only the signal path, $\mathcal O(MN(\log MN+D))$ per frame. Fig.~\ref{fig:cplx} compares the counts against frame size.

\section{Numerical Results}\label{sec:results}
\subsection{Setup}\label{sec:setup}
A frame carries $M=31$ delay bins and $N=37$ Doppler bins, so $n=1147$ is odd as Theorem~\ref{thm:symp} requires, with Doppler period $\nu_p=30$~kHz, bandwidth $B=930$~kHz and duration $T=1.233$~ms, as in \cite{mohammedFD,mattuFD,sheikhDuality}. The coupled channel has six paths with delays drawn uniformly over $[0,\tau_{\max}]$ and Dopplers on the line through the centre of the Doppler period, so that the DD support is a tilted strip of slope $s$; unless stated otherwise $B\tau_{\max}=16$ and $2T\nu_{\max}=16$ bins, which is $s=1$ and the regime in which neither coordinate domain is narrow. Pulse shaping uses the Gaussian filter of \cite{mohammedFD}, transmission is uncoded 4-QAM with perfect CSI except in Section~\ref{sec:est}, and the reference is direct DD-LMMSE applied to the dense matrix. Band widths are measured at a tolerance $\varepsilon_0=10^{-3}$ on the out-of-band energy.

\subsection{Structure, support and the selected domain}

\begin{figure}[t]\centering
\includegraphics[width=\columnwidth]{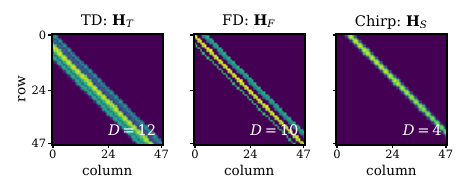}
\caption{The same coupled channel as a matrix in the three domains, shown on the leading $48\times48$ block of a frame with $M=21$, $N=19$ so that the bands are visible. The width at $\varepsilon_0=10^{-3}$ is $12$ diagonals in time, $10$ in frequency and $4$ in the selected chirp domain; the colour scale spans $40$~dB.}\label{fig:struct3}
\end{figure}
Fig.~\ref{fig:struct3} shows the matrices of the channel whose taps appear in Fig.~\ref{fig:symp}(a). Over the $125$ channels used below, the median widths are $15$ diagonals in time, $13$ in frequency and $5$ in the chirp domain selected by Corollary~\ref{cor:width}, which is the direction $(-1,1)$ orthogonal to the strip.

\begin{figure}[t]\centering
\includegraphics[width=\columnwidth]{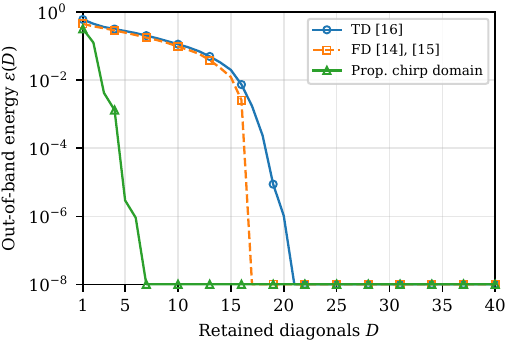}
\caption{Out-of-band energy against retained diagonals, averaged over $125$ channels. The two baselines are the branches of the duality receiver \cite{sheikhDuality}, the time branch from \cite{sheikhDuality} and the frequency branch from \cite{mohammedFD,mattuFD}. The selected chirp domain reaches $10^{-3}$ at five diagonals, where the coordinate domains are still above $10^{-1}$.}\label{fig:eps}
\end{figure}
\begin{figure}[t]\centering
\includegraphics[width=\columnwidth]{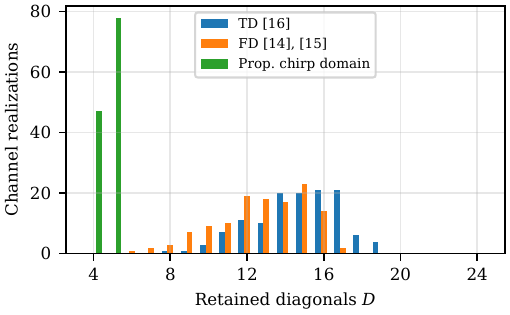}
\caption{Distribution of the selected width over the $125$ channels of Fig.~\ref{fig:ber}. The proposed domain needs four or five diagonals in every realization, while the two branches of the duality receiver \cite{sheikhDuality,mohammedFD,mattuFD} range from $8$ to $19$.}\label{fig:hist}
\end{figure}

Fig.~\ref{fig:hist} shows that this is not an average effect. Across the whole ensemble the selected chirp width takes only two values, four in $47$ channels and five in the remaining $78$, whereas the time branch ranges from $12$ to $19$ and the frequency branch from $8$ to $18$. The spread of the baselines is itself informative: it is the variation of the delay and Doppler extents from one realization to the next, and the chirp domain is insensitive to it because the thickness of the strip is governed by the filter and the jitter rather than by the spreads.

Fig.~\ref{fig:eps} plots the out-of-band energy. In the chirp domain it falls below $10^{-3}$ at five diagonals and keeps falling; in time and frequency it is still above $10^{-1}$ there, and reaches $10^{-3}$ only at thirteen to fifteen. The three curves are the same channel seen along three projections, which is the content of Corollary~\ref{cor:width}.

\begin{figure}[t]\centering
\includegraphics[width=\columnwidth]{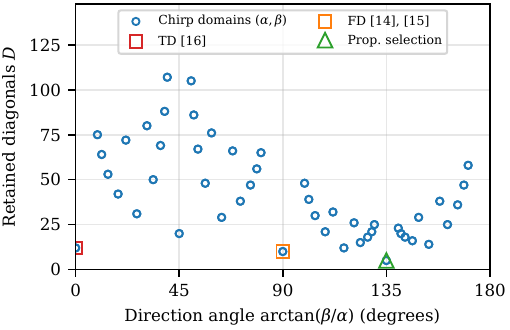}
\caption{Width against projection direction for one coupled channel, over all primitive directions with $|\alpha|,|\beta|\le6$. The two branches of the duality receiver \cite{sheikhDuality}, with the frequency branch from \cite{mohammedFD,mattuFD}, are marked. Time sits at $0^\circ$ and frequency at $90^\circ$; the minimum is at $135^\circ$, the normal to the strip, and the width there is less than half of either.}\label{fig:dirscan}
\end{figure}

Fig.~\ref{fig:dirscan} makes Corollary~\ref{cor:width} visible by scanning every primitive direction for a single channel. The width varies from $5$ to above $100$ diagonals across directions, time and frequency are two unremarkable points on that curve, at $12$ and $10$, and the minimum lies at the normal to the strip. The curve also justifies Lemma~\ref{lem:search}: it is smooth and strongly unimodal around the minimizer, so a reduction that follows the second moments finds the same point as the exhaustive scan.

\subsection{Dependence on the coupling}
\begin{figure}[t]\centering
\includegraphics[width=\columnwidth]{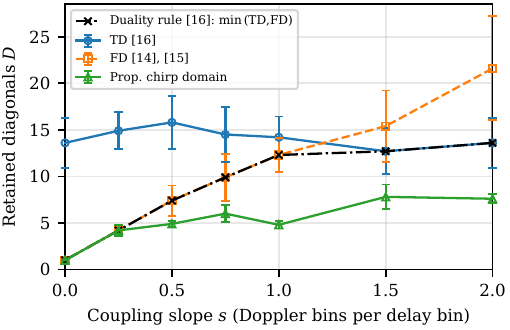}
\caption{Retained diagonals against coupling slope, ten channels per point, bars are one standard deviation. Time and frequency are each narrow only at one end, so the duality receiver of \cite{sheikhDuality}, which takes the better of the two, is still wide at every nonzero slope. The selected chirp domain is narrow throughout and reduces to frequency at zero slope.}\label{fig:slope}
\end{figure}
Fig.~\ref{fig:slope} sweeps the slope. At $s=0$ the Doppler spread vanishes, the frequency domain is optimal and the family returns it, with a single diagonal. As the slope grows the frequency width grows with it, from $4.2$ at $s=0.25$ to $21.6$ at $s=2$, while the time width stays near $14$ throughout, since the delay spread is fixed. The selected chirp width stays between $4.2$ and $7.8$. The crossover between the two coordinate domains near $s\approx1.3$ is precisely where a receiver restricted to them is worst, and where the chirp domain gains most.

The dash-dotted curve is the duality receiver of \cite{sheikhDuality}, which selects the better of time and frequency and therefore follows their lower envelope. It is optimal at $s=0$, where the family returns the frequency domain as well, but from $s=0.5$ onwards it is two to three times wider than the chirp selection: $7.4$ against $4.9$ at $s=0.5$, $12.3$ against $4.8$ at $s=1$, and $13.6$ against $7.6$ at $s=2$. Since cost grows as $D^2$, the gap in multiplications is between four- and seven-fold across the sweep, and the ranking never reverses: time and frequency are members of the family, so the selection of \eqref{eq:rule} can never be worse than the duality rule, and it is strictly better whenever the support is tilted.

\subsection{Optimality of the selected domain}
\begin{figure}[t]\centering
\includegraphics[width=\columnwidth]{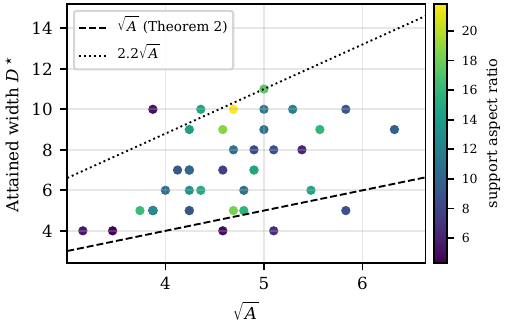}
\caption{Measured minimum width over the family against $\sqrt A$ for $40$ channels with slopes in $[0.3,2]$, four to eight paths and up to $8\%$ jitter. The converse of Theorem~\ref{thm:lb} holds in every case, with a median ratio of $1.58$.}\label{fig:area}
\end{figure}
Theorem~\ref{thm:lb} states that no member of the family achieves a width below $\sqrt A$. Fig.~\ref{fig:area} tests this on $40$ channels drawn with random slope, number of paths and jitter. The bound holds in every case; the ratio of the measured minimum to $\sqrt A$ has median $1.58$ and lies between $1.00$ and $2.16$. The reduction is therefore optimal over the family up to a factor below $2.2$, and the residual gap is the shape factor of the support: a strip of aspect ratio $\rho$ has minimum width $\sqrt{A/\rho}$, which approaches $\sqrt A$ only as the strip becomes square.

\subsection{Error rate}
\begin{figure}[t]\centering
\includegraphics[width=\columnwidth]{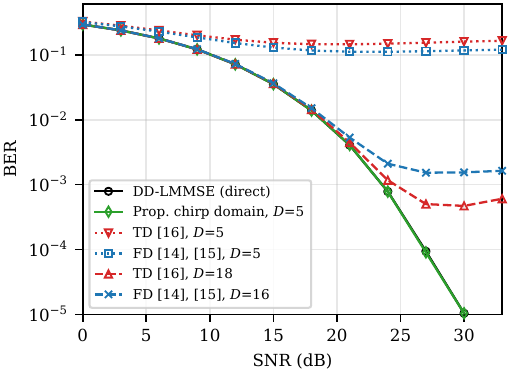}
\caption{BER on the coupled channel, $125$ channels and $2.9\times10^5$ bits per point. The baselines are the two branches of the duality receiver \cite{sheikhDuality}: the time branch of \cite{sheikhDuality} and the frequency branch of \cite{mohammedFD,mattuFD}. The chirp receiver with five diagonals reproduces direct DD-LMMSE; the two domains available to the duality receiver of \cite{sheikhDuality}, namely time \cite{sheikhDuality} and frequency \cite{mohammedFD,mattuFD}, both fail at five diagonals and still floor at the sixteen and eighteen diagonals they need.}\label{fig:ber}
\end{figure}
Fig.~\ref{fig:ber} is the main result. With five retained diagonals the chirp receiver is indistinguishable from direct DD-LMMSE over the whole range: $7.81\times10^{-4}$ against $7.85\times10^{-4}$ at $24$~dB, and $1.05\times10^{-5}$ for both at $30$~dB. Given the same budget of five diagonals the coordinate receivers do not work at all, flooring at $1.6\times10^{-1}$ in time and $1.2\times10^{-1}$ in frequency, because five diagonals capture a small fraction of a strip that is sixteen bins wide in each coordinate.

Raising their budgets to the widths they need, eighteen and sixteen, recovers the curve at moderate SNR but not at high SNR: the time receiver floors at $4.7\times10^{-4}$ and the frequency receiver at $1.5\times10^{-3}$, while the chirp receiver continues to $10^{-5}$. The reason is visible in Fig.~\ref{fig:eps}: at those widths the residual out-of-band energy is of order $10^{-3}$, and by the truncation analysis of \cite{sheikhDuality} it caps the post-equalization SINR, whereas in the chirp domain the same five diagonals leave a residual two orders of magnitude smaller. The chirp domain is therefore not only cheaper but exact at a budget where the coordinate domains are not.

\begin{figure}[t]\centering
\includegraphics[width=\columnwidth]{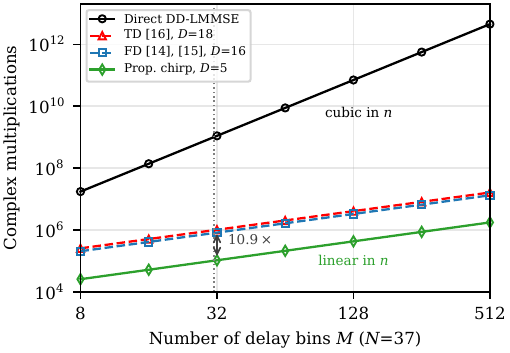}
\caption{Complex multiplications against frame size, for the widths each domain needs on the coupled channel, with the duality branches of \cite{sheikhDuality} and \cite{mohammedFD,mattuFD} as baselines. Direct equalization is cubic in $n=MN$; all three banded receivers are linear, with a constant set by $D^2$, so the five-diagonal band keeps its factor of $10.9$ over the time domain at every frame size. The dotted line marks $M=31$, the frame used in Section~\ref{sec:results}, where the $10.9\times$ gap is measured.}\label{fig:cplx}
\end{figure}

\begin{figure}[t]\centering
\includegraphics[width=\columnwidth]{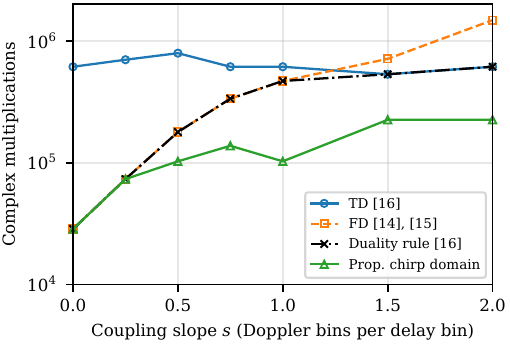}
\caption{Equalization cost against coupling slope, obtained by passing the measured widths of Fig.~\ref{fig:slope} through the operation counts of Theorem~\ref{thm:solve}. The duality rule \cite{sheikhDuality} follows the lower envelope of its two branches, the time branch of \cite{sheikhDuality} and the frequency branch of \cite{mohammedFD,mattuFD}; the proposed receiver is below it at every nonzero slope, by up to a factor of $4.6$.}\label{fig:costslope}
\end{figure}

\begin{table*}[t]\centering
\caption{Receivers on the Same Coupled Channel ($M=31$, $N=37$, $B\tau_{\max}=2T\nu_{\max}=16$ bins)}\label{tab:cost}
\setlength{\tabcolsep}{4pt}\small
\begin{tabular}{@{}llccccc@{}}
\toprule
Receiver & Domain & $D$ & Complex mult. & vs.\ direct & vs.\ duality rule & BER floor\\\midrule
Direct DD-LMMSE & Delay--Doppler & --- & $1.01\times10^{9}$ & --- & $0.08\times$ & none\\
Time domain \cite{sheikhDuality} & Time & 18 & $9.94\times10^{5}$ & $1016\times$ & $0.80\times$ & $4.7\times10^{-4}$\\
Frequency domain \cite{mohammedFD,mattuFD} & Frequency & 16 & $7.92\times10^{5}$ & $1275\times$ & $1\times$ (selected) & $1.5\times10^{-3}$\\
\textbf{This work} & \textbf{Chirp $(-1,1)$} & $\mathbf{5}$ & $\mathbf{9.09\times10^{4}}$ & $\mathbf{11111\times}$ & $\mathbf{8.7\times}$ & \textbf{none}\\\bottomrule
\end{tabular}
\end{table*}
Fig.~\ref{fig:cplx} fixes the channel and varies the frame size: direct equalization is cubic in $n=MN$ while all three banded receivers are linear, so the factor of $10.9$ between the proposed receiver and the time branch is kept at every size rather than being an artefact of the frame of Section~\ref{sec:setup}. Fig.~\ref{fig:costslope} does the complementary experiment, fixing the frame and varying the geometry, which is what a receiver designer budgets for. The duality rule tracks whichever of its two branches is narrower, so its cost rises with slope until the time branch takes over near $s\approx1.3$ and then flattens at the price of the delay spread. The proposed receiver is never above it and is below it everywhere the support is tilted, by a factor of $1.7$ at $s=0.5$, $4.6$ at $s=1$ and $2.7$ at $s=2$; the two coincide only at $s=0$, where the family returns the frequency domain.

Table~\ref{tab:cost} converts widths into operation counts. The second and third rows are the two domains available to the duality receiver of \cite{sheikhDuality}: the time-domain branch is from \cite{sheikhDuality} and the frequency-domain branch from \cite{mohammedFD,mattuFD}, and the rule of \cite{sheikhDuality} selects whichever is narrower. On this channel it selects frequency, since $13$ diagonals are needed there against $15$ in time, and reaching the direct curve costs it $16$ diagonals and $7.92\times10^{5}$ multiplications. The chirp receiver needs five diagonals and $9.09\times10^{4}$, a factor of $8.7$ below the branch that \cite{sheikhDuality} selects and $10.9$ below its time branch, and it is the only receiver in the table other than direct equalization with no error floor. Relative to direct equalization the reduction is four orders of magnitude.

\subsection{Comparison with prior receivers}
\begin{table*}[t]\centering
\caption{Comparison With Prior Low-Complexity Receivers for Doubly Spread Channels}\label{tab:prior}
\setlength{\tabcolsep}{4pt}
\begin{tabular}{@{}p{0.15\textwidth}p{0.19\textwidth}p{0.19\textwidth}p{0.19\textwidth}p{0.20\textwidth}@{}}
\toprule
& FD Zak-OTFS \cite{mohammedFD,mattuFD} & TD Zak-OTFS \cite{sheikhDuality} & AFDM \cite{afdm2,afdmband} & This work\\\midrule
Waveform & Zak-OTFS & Zak-OTFS & Chirp carriers & Zak-OTFS\\
Processing domain & Frequency & Time or frequency & Chirp, fixed rate & Chirp, rate selected\\
Band set by & Doppler spread & Delay or Doppler spread & Chirp rate and spreads & Projection along a chosen direction\\
Coupled channels & Wide band & Wide band & Rate rule is derived for separable supports & Band follows the strip\\
Wrap-around & Extended vector / null space & Exact border & Null symbols inserted & Exact border\\
Degrees of freedom & Reduced & Full & Reduced & Full\\
Solver & Banded inverse / CG & Direct Cholesky & Banded LDL & Direct Cholesky\\
Optimality of domain & Not applicable & Best of two & Heuristic rate & Optimal over $\mathrm{SL}(2,\Z_n)$, Theorem~\ref{thm:lb}\\\bottomrule
\end{tabular}
\end{table*}
Table~\ref{tab:prior} places the receiver beside the three families of low-complexity receivers for doubly spread channels. The frequency-domain and time-domain Zak-OTFS receivers are the two coordinate members of our family, so the comparison with them is quantitative and appears in Table~\ref{tab:cost}. AFDM differs in kind: it replaces the carrier waveform by chirps and fixes the chirp rate at the transmitter from the Doppler spread, which is the right choice for separable supports but not for coupled ones, and its banded detector inserts null symbols. Here the chirp rate is a receiver-side variable, chosen per channel realization after the estimate is available, and the frame keeps all $MN$ degrees of freedom.

\subsection{Robustness}
\begin{figure}[t]\centering
\includegraphics[width=\columnwidth]{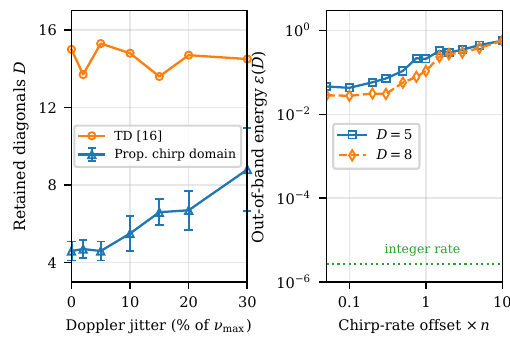}
\caption{Robustness. Left: Doppler jitter about the coupling line, ten channels per point, bars are one standard deviation; the selected width degrades gracefully towards the time-domain width. Right: out-of-band energy at fixed $D$ as the chirp rate leaves the integer lattice, with the offset measured in units of $1/n$. At the integer rate $\varepsilon(5)=3\times10^{-6}$ (dotted line); an offset of one twentieth of $1/n$ already raises it to $4\times10^{-2}$, and the structure is gone well before the offset reaches one.}\label{fig:robust}
\end{figure}
Real links are not perfectly coupled, so Fig.~\ref{fig:robust} (left) perturbs each path's Doppler by a fraction of $\nu_{\max}$. The selected width grows gracefully, from $4.6$ diagonals at zero jitter to $5.5$ at $10\%$, $6.7$ at $20\%$ and $8.8$ at $30\%$, while the time-domain width stays near $14$. Even at $30\%$ jitter, when the strip has become a cloud, the chirp domain is still a factor of $1.6$ narrower than time, so the method degrades to the coordinate case rather than failing.

Fig.~\ref{fig:robust} (right) is the experimental counterpart of Lemma~\ref{lem:integer}, and it also fixes the scale on which that lemma bites. Rather than report a width, which saturates at the search limit as soon as the band dissolves, we fix $D$ and measure the residual out-of-band energy as the rate drifts off the integer, with the offset expressed in units of $1/n$. At the integer rate $\varepsilon(5)=3\times10^{-6}$. An offset of $0.05/n$, that is five hundredths of one unit in a frame of $n=1147$, already raises it to $4\times10^{-2}$, four orders of magnitude, and by an offset of $1/n$ it is $0.21$: a fifth of the channel power lies outside any five diagonals. The tolerance is therefore not a small fraction of a bin, as one might expect from a continuity argument, but a small fraction of $1/n$, because the chirp phase accumulates as $c\,t^2$ and a mismatch of $\delta$ produces a phase error of order $\delta n$ at the frame edge. In practice the rate must be set exactly, and the optimal real direction rounded to a primitive integer one rather than tracked continuously.

\subsection{Selection from an estimated channel}\label{sec:est}
\begin{figure}[t]\centering
\includegraphics[width=\columnwidth]{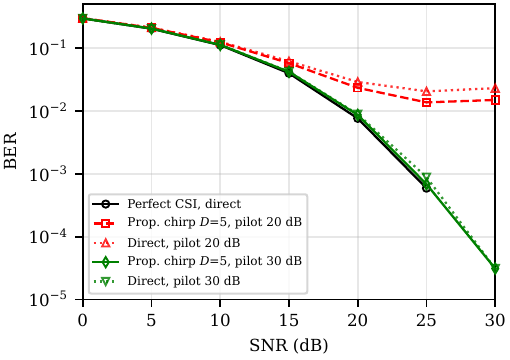}
\caption{BER when the domain and the band are chosen from a noisy channel estimate, $20$ channels. At a pilot SNR of $30$~dB the chirp receiver tracks perfect-CSI performance; at $20$~dB it is slightly better than direct equalization on the same estimate.}\label{fig:est}
\end{figure}
The receiver chooses its domain from an estimate, so Section~\ref{sec:est} repeats the experiment with $\hat h=h+e$, the error normalized to a pilot SNR as in \cite{sheikhDuality}. Two things matter. First, selection is robust: the direction chosen from the estimate equals the direction chosen from the true channel in $20$ of $20$ channels at both $20$ and $30$~dB pilot SNR, because the strip survives noise even when individual taps do not. The selected width grows from $5.0$ at $30$~dB to $6.5$ at $20$~dB, which is the estimation noise filling in the gaps of the support.

Second, performance follows the estimate rather than the method. At $30$~dB pilot SNR the chirp receiver with five diagonals matches the perfect-CSI curve to within $2\times10^{-5}$ at $30$~dB SNR. At $20$~dB both the chirp receiver and direct equalization floor, at $1.3\times10^{-2}$ and $2.0\times10^{-2}$; the chirp receiver is the better of the two, because the retained band rejects the estimation noise that lies outside it, the same effect reported for the coordinate domains in \cite{sheikhDuality}.

\section{Conclusion}
Time and frequency are not two options but two members of a family of chirp domains, generated by the Fourier transform and integer chirps, acting on the delay--Doppler plane by symplectic change of coordinates. In every member the Zak-OTFS channel is a weighted sum of delay and Doppler shifts, so the band width is a one-dimensional projection of the channel support, and the best domain is the one that projects along the support. For coupled channels, where both coordinate projections are wide, the selected domain is several times narrower than either, and since cost grows as the square of the width the saving is an order of magnitude. A converse shows that no member of the family does better than the square root of the support area, and over $40$ channels the measured minima exceed that bound by a median factor of $1.58$ and never by more than $2.2$. The band is preserved only on the integer lattice, which turns domain selection into an integer problem solved by lattice reduction.

Two directions follow. The first is multiple antennas, where each link has its own support and the receiver must choose one domain for all of them, a question of simultaneous reduction. The second is time variation of the geometry: in a non-terrestrial link the coupling slope drifts as the satellite moves, so the optimal direction is a slowly varying integer, and tracking it costs nothing but raises the question of how often the factorization must be recomputed.

\bibliographystyle{IEEEtran}
\bibliography{IEEEabrv,zak_otfs_symplectic_references}
\end{document}